\documentclass{aastex701}

\shorttitle{Recent Brightening of the Night Sky in Southern Arizona}
\shortauthors{Falco}

\newcommand{\pyr}{\%\,yr$^{-1}$}
\newcommand{\msq}{mag\,arcsec$^{-2}$}

\begin{document}

\title{Recent Brightening of the Night Sky in Southern Arizona: Zenith
  Trends from Five Dark Sky Network Stations}
\correspondingauthor{Emilio E. Falco}
\author[0000-0002-7061-6519]{Emilio E. Falco}
\affiliation{Southern Arizona Chapter, DarkSky International,
  Tucson, AZ 85721, USA}
\email{chair@darkskysoaz.org}

\begin{abstract}
We measure trends in zenith night-sky brightness (NSB) at Dark Sky
Network (DSN) stations in southern Arizona, 6 to 234~km from Tucson. We
compare them with trends in satellite measurements of upward radiance
for the brightest contributors to the NSB within these distances, the
Tucson and Phoenix metropolitan areas. Weekly median clear-sky NSB is
modeled as the sum of a Milky Way term, annual and semi-annual
harmonics, a solar-cycle term proportional to the F10.7 flux, and a
linear trend attributed to artificial light; we derive uncertainties
from a block bootstrap that refits the full model. Over 2022--2026, the
two stations within 30~km of Tucson, an urban-fringe site in Tucson and
the Mt Bigelow observatory, brighten by $2.8\pm0.6$ and $2.0\pm0.5$\pyr{}
in total zenith radiance, a mean of $2.4\pm0.4$\pyr. The more distant
stations show no trend: Kitt Peak (70~km) $-1.3\pm1.1$\pyr{} over
2023--2026, and Sugarloaf Mountain (152~km) and Cosmic Campground
(232~km, in New Mexico, only 6~km E of Arizona) $+0.05\pm0.54$\pyr{} over
2017--2026 and $-0.9\pm0.7$\pyr{} over 2018--2026, after allowing for a
sensor replacement at Cosmic Campground; a second sensor 7~km from
Sugarloaf confirms the null result there. Upward radiance from Tucson
grew by $5.2\pm0.6$\pyr{} over 2022--2026, after little or slower growth
in 2017--2021; Phoenix steadily grew by $4.3\pm0.3$\pyr{} over the same
period. The ratio of zenith to satellite trends implies that artificial
light makes up at least about half of the zenith NSB in Tucson and at Mt
Bigelow; NOAA-20, whose radiance grows 0.8--1.3\pyr{} more slowly than
Suomi-NPP's in the same regions, would raise it to about two-thirds. A
Mt Lemmon sensor 6~km from Mt Bigelow brightens by $2.5\pm0.4$\pyr{}
over 2019--2026 once the offset of a 2025 sensor replacement, measured
against Mt Bigelow, is removed, in agreement with the near stations;
unmodeled, the same step would have produced a spurious, faster trend,
illustrating the need to cross-check single-sensor trends in a
monitoring network.
\end{abstract}


\section{Introduction} \label{sec:intro}

Artificial light at night is increasing worldwide, but satellite and
ground-based estimates of its growth disagree. Satellite radiometers
such as VIIRS-DNB \citep{chen2017} are insensitive to the blue
emission of white LEDs \citep{elvidge2017}
and measure upward rather than scattered light,
whereas ground-based measures of NSB respond directly to the light that
brightens the sky. Citizen-science star counts suggest that the night
sky has brightened by close to 10\% per year globally over 2011--2022
\citep{kyba2023}, considerably faster than satellite trends. Long,
stable photometric records at fixed sites provide an independent
measurement.

The DSN \citep[hereafter Paper~I]{paper1} operates Sky Quality Meter
(SQM) and TESS-W photometers across southern Arizona, including stations
at professional observatories near Tucson and at remote reference sites.
Paper~I developed a model that separates the natural components of the
zenith brightness (Milky Way, seasonal and solar-cycle variations) from
a long-term artificial component, and applied it to the nine-year record
at Sugarloaf Mountain, finding no measurable change. Here we apply the
same model to further stations to ask whether, and how fast, the sky
near Tucson is brightening, and how far from the city the brightening
extends.

\section{Data} \label{sec:data}

\subsection{Stations} \label{sec:stations}

Table~\ref{tab:fits} lists the five stations of the main analysis,
together with the Mt Lemmon sensor used as a check (see below);
distances are approximate great-circle distances from central Tucson and
Phoenix. Tucson (DSN029-T; 32.266$^\circ$N, 110.961$^\circ$W, 716~m) is
a TESS-W photometer on the urban fringe, 6~km from downtown. Mt Bigelow
(DSN006-S; 32.417$^\circ$N, 110.733$^\circ$W, 2518~m) is an SQM at the
Mt Bigelow observatory in the Santa Catalina Mountains, 28~km northeast
of Tucson. Kitt Peak (DSN043-S; 31.962$^\circ$N, 111.600$^\circ$W,
2070~m) is an SQM at Kitt Peak National Observatory, 70~km
west-southwest of Tucson and 171~km south-southwest of Phoenix,
operating since 2023-03. The remote reference sites are Sugarloaf
Mountain (DSN003-S; 32.018$^\circ$N, 109.321$^\circ$W, 2089~m) in
Chiricahua National Monument, 154~km east of Tucson, and Cosmic
Campground (DSN035-S; 33.480$^\circ$N, 108.923$^\circ$W, 1634~m), an
International Dark Sky Sanctuary in New Mexico, 234~km northeast of
Tucson and 61~km from the town and mine of Morenci, its nearest sizeable
light source. The Cosmic Campground SQM was replaced on 2023-06-07,
during a gap in its record (Section~\ref{sec:results}).

Two further sensors are used as checks. Bonita (DSN042-S;
32.009$^\circ$N, 109.389$^\circ$W, 1570~m), 7~km from Sugarloaf, has a
record from 2018-02 to 2026-10 and serves as a cross-check of Sugarloaf
(Section~\ref{sec:crosscheck}). A Mt Lemmon SQM (DSN019-S;
32.443$^\circ$N, 110.789$^\circ$W, 2788~m), 6~km from Mt Bigelow and
28~km from Tucson, has a record from 2019-01 to 2026-06 with a gap from
2021-06 to 2021-12; its sensor was replaced on 2025-09-21, and it serves
as a cross-check of Mt Bigelow (Section~\ref{sec:crosscheck}). A second
sensor at Cosmic Campground (DSN040-S) began operating in 2024-10, too
recently for a trend comparison, but it serves as a check of the current
DSN035-S unit (Section~\ref{sec:results}).

\subsection{Weekly series} \label{sec:weekly}

From each station's 10-minute record we keep readings taken under the
standard nightly conditions of Paper~I (Sun below $-18^\circ$, Moon
below $-10^\circ$) and form weekly medians, retaining weeks whose median
reading has $\chi^2<0.009$ (Paper~I). For TESS-W this cut has little
power to separate clear from cloudy conditions
\citep[hereafter Paper~II]{paper2}, so residual cloud adds scatter to
the Tucson series. Weeks outside a valid magnitude range are excluded
(15--22.5~\msq; 20.2--21.7 at Mt Bigelow). The Sugarloaf fit uses data
up to 2025-08-05, before an instrument fault. The Tucson record begins
in July 2017, but the 2017--2018 weeks are followed by a nine-month gap
and show about twice the scatter of later data; we fit from 2019-08 and
report the full-record result for comparison
(Section~\ref{sec:results}).

\section{Method} \label{sec:method}

We fit each weekly series in two steps, following Paper~I. Step~1
removes the Milky Way contribution, modeled with sinusoids in the
Galactic latitude and longitude of the zenith, together with annual and
semi-annual harmonics (nine parameters including the intercept). Step~2
fits the Step-1 residuals jointly by least squares to two mean-centred
regressors: the solar 10.7-cm flux (weekly mean of the adjusted flux,
smoothed over 26 weeks) and time. The time coefficient is the LP slope
$\beta$ in \msq\,yr$^{-1}$; negative values denote brightening. We
convert it to a growth rate of total zenith radiance,
$100\,(10^{-0.4\beta}-1)$\pyr. A single 11-parameter joint fit gives LP
slopes within 0.002~mag\,yr$^{-1}$ of the two-step values at every
station. Where a sensor was replaced during the record (Mt Lemmon and
Cosmic Campground; Sections~\ref{sec:results} and
\ref{sec:crosscheck}), the offset it introduces is either fitted in
Step~2, as a regressor that is zero before the replacement date and one
after it, jointly with the solar and trend terms, or, where it is known,
held at that value and removed from the data before Step~1.

We express the solar term as the change in zenith brightness per
100~sfu of smoothed F10.7, which, unlike a peak-to-peak amplitude over a
record's own flux range, is comparable between records that sample
different parts of the solar cycle. Uncertainties are $1\sigma$ from a
circular block bootstrap (1000 resamples of 13-week blocks), in which
both steps are refitted for every resample; Newey--West standard errors
conditional on Step~1 are smaller, by up to about a third. Where the
solar and trend terms are strongly correlated (records that begin near
solar minimum), the bootstrap errors reflect that degeneracy.

We tested the choice of solar regressor at Tucson, Mt Bigelow and
Sugarloaf. Replacing F10.7 with the daily sunspot number
\citep{silso}, averaged and smoothed in the same way, changes the
trends by less than 0.03\pyr{} and leaves the RMS unchanged. Adding the
weekly mean geomagnetic Ap index \citep{matzka2021} as a further
Step-2 regressor, fitted jointly with the solar and trend terms, changes
the trends by at most 0.2\pyr{} ($0.4\sigma$) and reduces the RMS by
less than 0.001~mag. Its coefficient is small and of inconsistent sign
($-0.010$ to $+0.011$~mag per 10~Ap), as expected when weekly medians
average over the brightenings caused by short-lived geomagnetic storms.
We therefore keep F10.7 as the only solar regressor. We also tested
aerosols, using the monthly aerosol optical depth (AOD) at 550~nm from
the VIIRS-DNB Deep Blue Level-3 product on a $1^\circ$ grid (Suomi NPP;
\citealt{hsu2019}), assigned to each week by month and fitted jointly as
a further Step-2 regressor after removing the part explained by the
Step-1 terms. The AOD has a strong seasonal cycle (about 0.03 in winter,
0.11 in late summer) and peaks during the 2020 wildfire season, but no
long-term trend (less than 0.0015~yr$^{-1}$ at every station). Adding it
changes the trends by at most 0.8\pyr{} ($0.8\sigma$, Kitt Peak) and by
$0.3\sigma$ or less elsewhere, and its coefficient is consistent with
zero except at Kitt Peak ($+0.18\pm0.08$~mag per 0.1~AOD, probably
because summer aerosol and residual monsoon cloud coincide) and,
marginally, Mt Lemmon ($-0.08\pm0.04$~mag). Aerosols therefore do not
account for the trends.

\section{Results} \label{sec:results}

Table~\ref{tab:fits} summarizes the fits. All five stations show a
positive solar term, as expected from the response of natural airglow to
solar activity. The two stations within 30~km of Tucson brighten
significantly over their full records: Tucson by $1.9\pm0.6$\pyr{}
(2019-08 to 2026-02) and Mt Bigelow by $2.0\pm0.5$\pyr{}
($0.09\pm0.02$~mag over 4.2~yr). The more distant stations show no
change: Kitt Peak $-1.3\pm1.1$\pyr{} over 3.2 years, $1.2\sigma$ from
zero; Sugarloaf $+0.05\pm0.54$\pyr{} over 9.5 years, consistent with
Paper~I; and Cosmic $-0.9\pm0.7$\pyr{} over 7.9 years. Cosmic's SQM was
replaced on 2023-06-07, during a gap in its record. We remove an offset
of $-0.11$~mag before fitting: fitted instead, the offset comes out at
$-0.12$~mag, the new unit reading brighter, and its cause is not a
change in processing. Unihedron's logging software (UDM) corrects for
the transmission of the weatherproof window by lowering the meter's
light-calibration offset, typically by 0.11~mag
\citep[][\S~9.1.2]{unihedron2026}; the cover-offset value in the logger
headers, 0.11 from 2021 onward for both the old unit (serial 4074) and
its replacement (serial 6744), is a comment only and is not applied to
the readings (Unihedron, priv.\ comm.). A free step at 2021-01-01, where
that comment first appears, is $-0.00\pm0.03$~mag, confirming that
nothing changed then. No owner of the units in this study changed their
factory calibration (priv.\ comm.), so the step at the replacement
reflects the calibration difference between the two units. Their
light-calibration offsets, read from the meters, are 19.83~mag (serial
4074) and 19.95~mag (serial 6744); each offset compensates for its own
sensor's sensitivity, and the difference, which on its own would make
the new unit read 0.12~mag fainter, has the opposite sign to the step,
so the offsets do not account for it. A second SQM at the same site
(DSN040-S, serial 7240, light-calibration offset 19.86~mag), operating
since 2024-10, reads $0.11\pm0.01$~mag brighter than DSN035-S at night
(0.09~mag in twilight), with no significant relative drift
($+0.02\pm0.01$~mag\,yr$^{-1}$ over 1.7~yr); offsets of this size thus
occur between current units, and the old unit's calibration relative to
its replacement is uncertain by about as much. Without it, Cosmic gives
$+0.27\pm0.80$\pyr{} and a solar term of $+0.196\pm0.042$~mag per
100~sfu, twice Sugarloaf's, because the offset coincides with the rise
of the solar cycle; with it, the solar term drops to $+0.152\pm0.035$~mag
per 100~sfu, within $1.2\sigma$ of Sugarloaf's. With the offset fitted
rather than fixed, Cosmic gives $-1.0\pm1.0$\pyr; with the solar term
also fixed at Sugarloaf's value, it gives $-0.1\pm0.4$\pyr. Mt Lemmon,
with its solar term fixed and the offset of its 2025 sensor replacement
removed, brightens by $2.5\pm0.4$\pyr{} over 7.5 years
(Figure~\ref{fig:lemmon}; Section~\ref{sec:crosscheck}).

Because VIIRS-DNB shows the growth of artificial light accelerating
after 2021 (Section~\ref{sec:sat}), we split the Tucson record at
2022-01, fixing the solar term at its full-record value (+0.014~mag per
100~sfu). The zenith brightens by $+2.8\pm0.6$\pyr{} over 2022-01 to
2026-02 ($0.12\pm0.02$~mag over 4.1~yr) and by $+1.9\pm1.6$\pyr{} over
2019-08 to 2021-12. The two segments differ by $0.9\pm1.7$\pyr: the
TESS record is consistent with the acceleration but cannot establish it
on its own. Over 2022--2026, Tucson and Mt Bigelow agree, with a
weighted mean of $2.4\pm0.4$\pyr. The three distant stations together
give $-0.4\pm0.4$\pyr{} (their full records); the near and distant
groups differ by $2.8\pm0.6$\pyr, about $5\sigma$.

The Mt Bigelow record runs from the rise of solar cycle 25 into its
decline, so its solar and trend terms are nearly independent
(correlation $-0.3$); the same holds for the Tucson 2022--2026 segment
and, with the opposite sign, for Kitt Peak. The full Tucson, Sugarloaf
and Cosmic records begin near solar minimum, and the two terms are
strongly correlated ($-0.84$, $-0.88$ and $-0.84$); their trend errors
include this degeneracy. Fitting the full Tucson record from 2017 gives
$+2.8\pm0.7$\pyr, but with a solar term of the wrong sign; starting in
2019-08 removes that anomaly and reduces the residual RMS from 0.110 to
0.089~mag.

\begin{deluxetable*}{lcccccc}
\tabletypesize{\scriptsize}
\tablecaption{Two-step model fits to weekly median zenith NSB, ordered
  by distance from Tucson. Negative LP slopes indicate brightening;
  growth rates refer to total zenith radiance. Uncertainties are
  $1\sigma$ from the block bootstrap. Distances are from the centroid of
  the Tucson polygon (Appendix~\ref{app:regions}). \label{tab:fits}}
\tablehead{\colhead{} & \colhead{Tucson} & \colhead{Mt Bigelow} &
  \colhead{Mt Lemmon} & \colhead{Kitt Peak} & \colhead{Sugarloaf} &
  \colhead{Cosmic}}
\startdata
Station & DSN029-T & DSN006-S & DSN019-S & DSN043-S & DSN003-S & DSN035-S \\
Sensor & TESS-W & SQM & SQM & SQM & SQM & SQM \\
Distance from Tucson (km) & 8 & 28 & 28 & 71 & 151 & 232 \\
Record fitted & 2019-08 -- 2026-02\tablenotemark{a} &
  2022-03 -- 2026-06 & 2019-01 -- 2026-06\tablenotemark{d} &
  2023-03 -- 2026-06 & 2017-03 -- 2025-07\tablenotemark{b} &
  2018-07 -- 2026-06\tablenotemark{e} \\
Weeks fitted & 293 & 200 & 350 & 161 & 429 & 341 \\
$r$(F10.7, $t$) & 0.86 & 0.06 & 0.84 & $-0.43$ & 0.88 & 0.85 \\
Seasonal harmonics, p-p (mag) & 0.081 & 0.131 & 0.121 & 0.282 & 0.339 & 0.347 \\
Solar term (mag per 100 sfu) & $+0.014\pm0.025$ & $+0.082\pm0.026$ &
  $+0.060$\tablenotemark{d} & $+0.125\pm0.050$ & $+0.097\pm0.031$ &
  $+0.152\pm0.035$ \\
LP slope (\msq\,yr$^{-1}$) & $-0.020\pm0.006$ & $-0.022\pm0.006$ &
  $-0.026\pm0.004$ & $+0.014\pm0.012$ & $-0.0005\pm0.0058$ &
  $+0.009\pm0.007$ \\
Zenith brightening (\pyr) & $+1.9\pm0.6$ & $+2.0\pm0.5$ & $+2.5\pm0.4$ &
  $-1.3\pm1.1$ & $+0.05\pm0.54$ & $-0.9\pm0.7$ \\
Zenith brightening 2022--2026 (\pyr) & $+2.8\pm0.6$\tablenotemark{c} &
  $+2.0\pm0.5$ & $+0.7\pm0.4$ & \nodata & \nodata & \nodata \\
LP change over record (mag) & $-0.13\pm0.04$ & $-0.09\pm0.02$ &
  $-0.20\pm0.03$ & $+0.05\pm0.04$ & $-0.005\pm0.056$ & $+0.07\pm0.06$ \\
Correlation (solar, LP) & $-0.84$ & $-0.22$ & \nodata & $+0.35$ &
  $-0.88$ & $-0.84$ \\
RMS after MW / full model (mag) & 0.099 / 0.089 & 0.099 / 0.093 &
  0.137 / 0.108 & 0.104 / 0.098 & 0.122 / 0.116 & 0.128 / 0.117 \\
\enddata
\tablenotetext{a}{The record starts in 2017-07; see
  Section~\ref{sec:weekly}.}
\tablenotetext{b}{Training window ends 2025-08-05 (Paper~I).}
\tablenotetext{c}{Fit from 2022-01 with the solar term fixed at
  +0.014~mag per 100~sfu.}
\tablenotetext{d}{Solar term fixed at $(1-f)$ times Sugarloaf's value,
  with $f=0.38$ from Mt Bigelow (Section~\ref{sec:neardist}); the
  instrumental offset of the sensor replacement on 2025-09-21,
  $-0.15$~mag measured against Mt Bigelow at night and in twilight, is
  removed before fitting (Sections~\ref{sec:method} and
  \ref{sec:crosscheck}).}
\tablenotetext{e}{An offset of $-0.11$~mag (fitted value $-0.12$~mag)
  is removed for the sensor replacement on 2023-06-07
  (Section~\ref{sec:results}).}
\end{deluxetable*}

\begin{figure*}[htbp]
\centering
\includegraphics[width=0.85\textwidth]{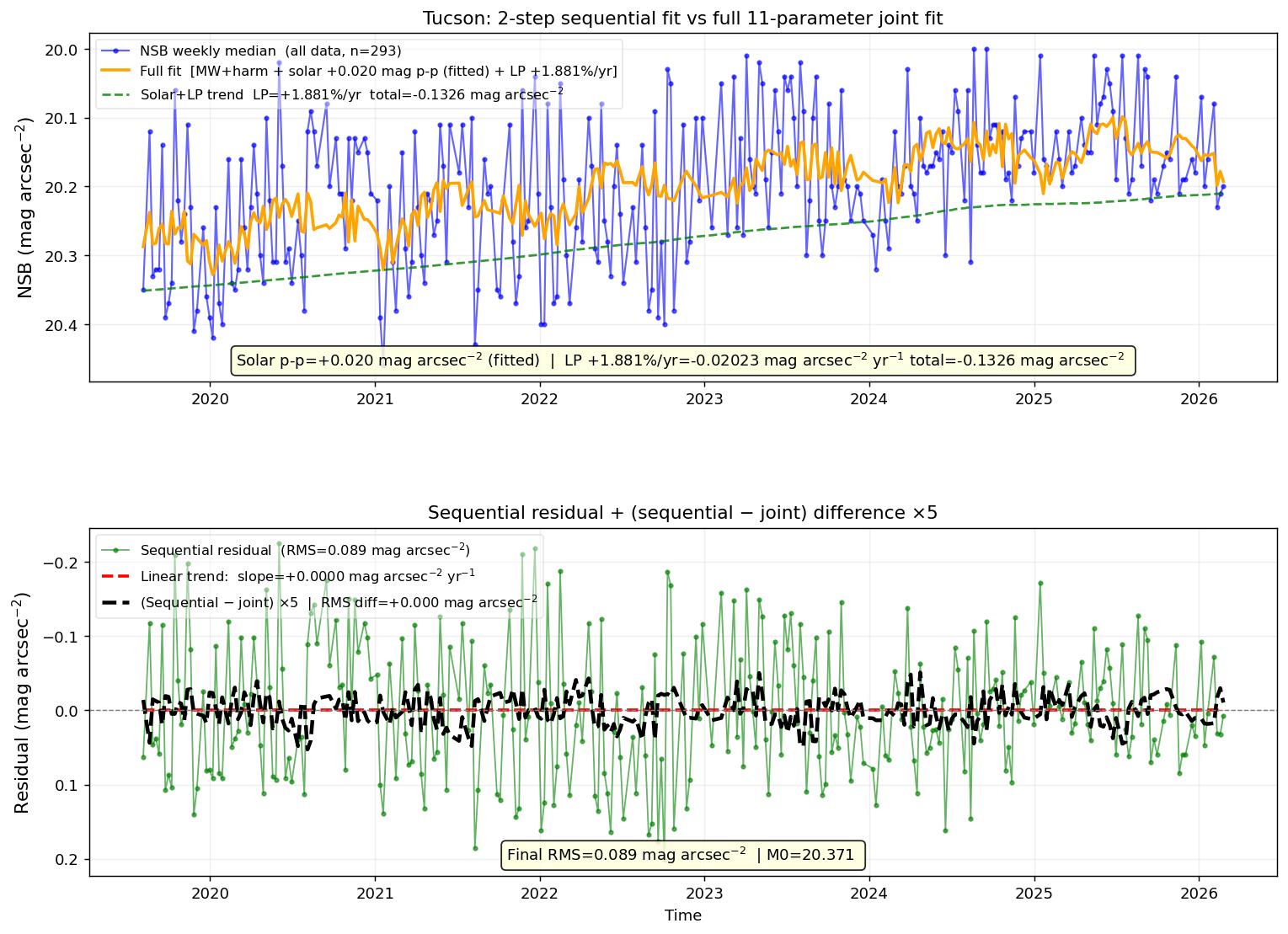}
\caption{Tucson (DSN029-T, TESS-W), 2019-08 to 2026-02. Top: weekly
  median zenith NSB (blue) with the full two-step model (orange) and the
  solar plus LP terms alone (green, dashed). Bottom: residuals from the
  two-step fit, with the difference between the two-step and
  11-parameter joint fits ($\times5$). \label{fig:tucson}}
\end{figure*}

\begin{figure*}[htbp]
\centering
\includegraphics[width=0.85\textwidth]{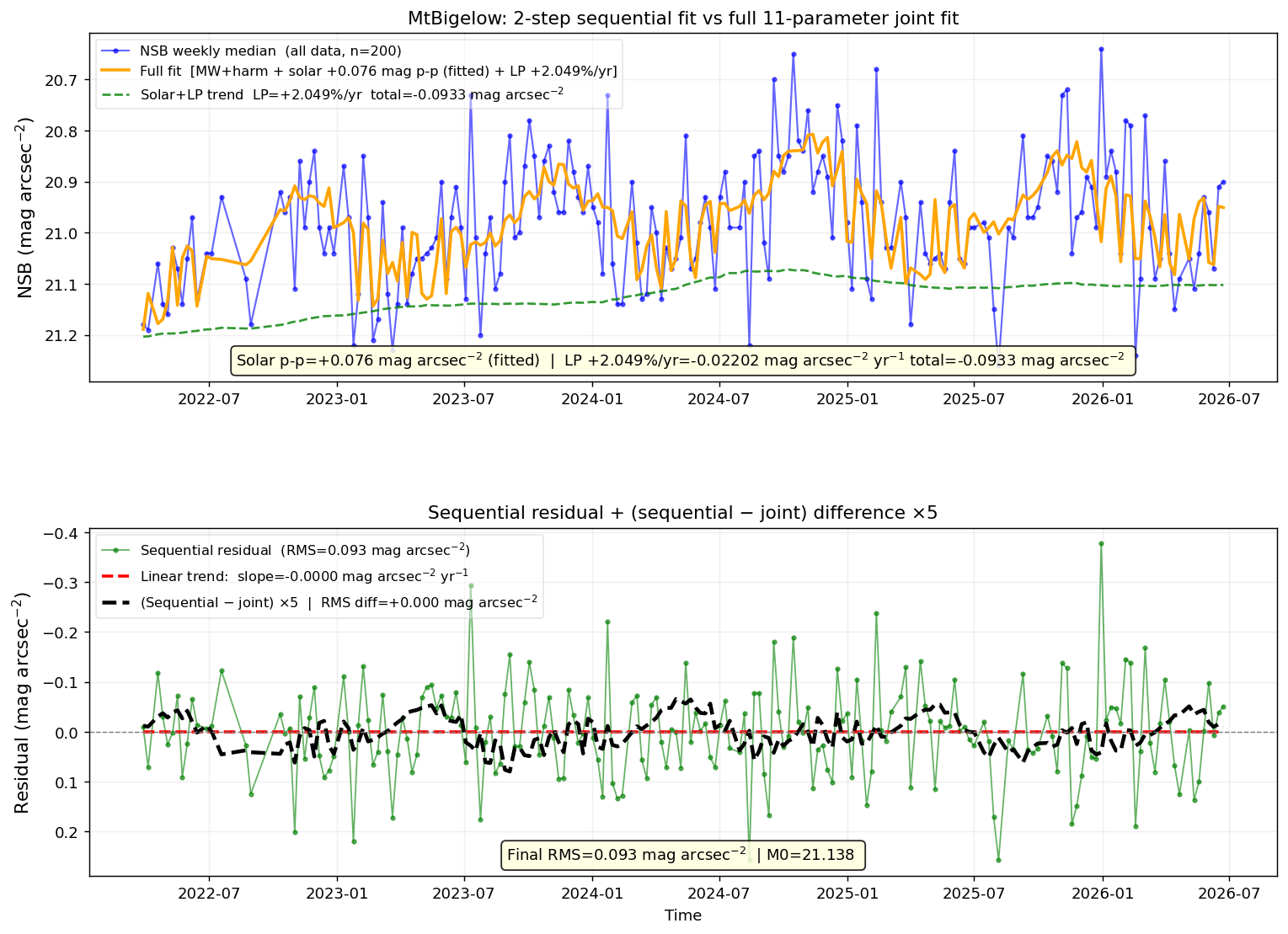}
\caption{As Figure~\ref{fig:tucson}, for Mt Bigelow (DSN006-S), 2022-03
  to 2026-06. \label{fig:bigelow}}
\end{figure*}

\begin{figure*}[htbp]
\centering
\includegraphics[width=0.85\textwidth]{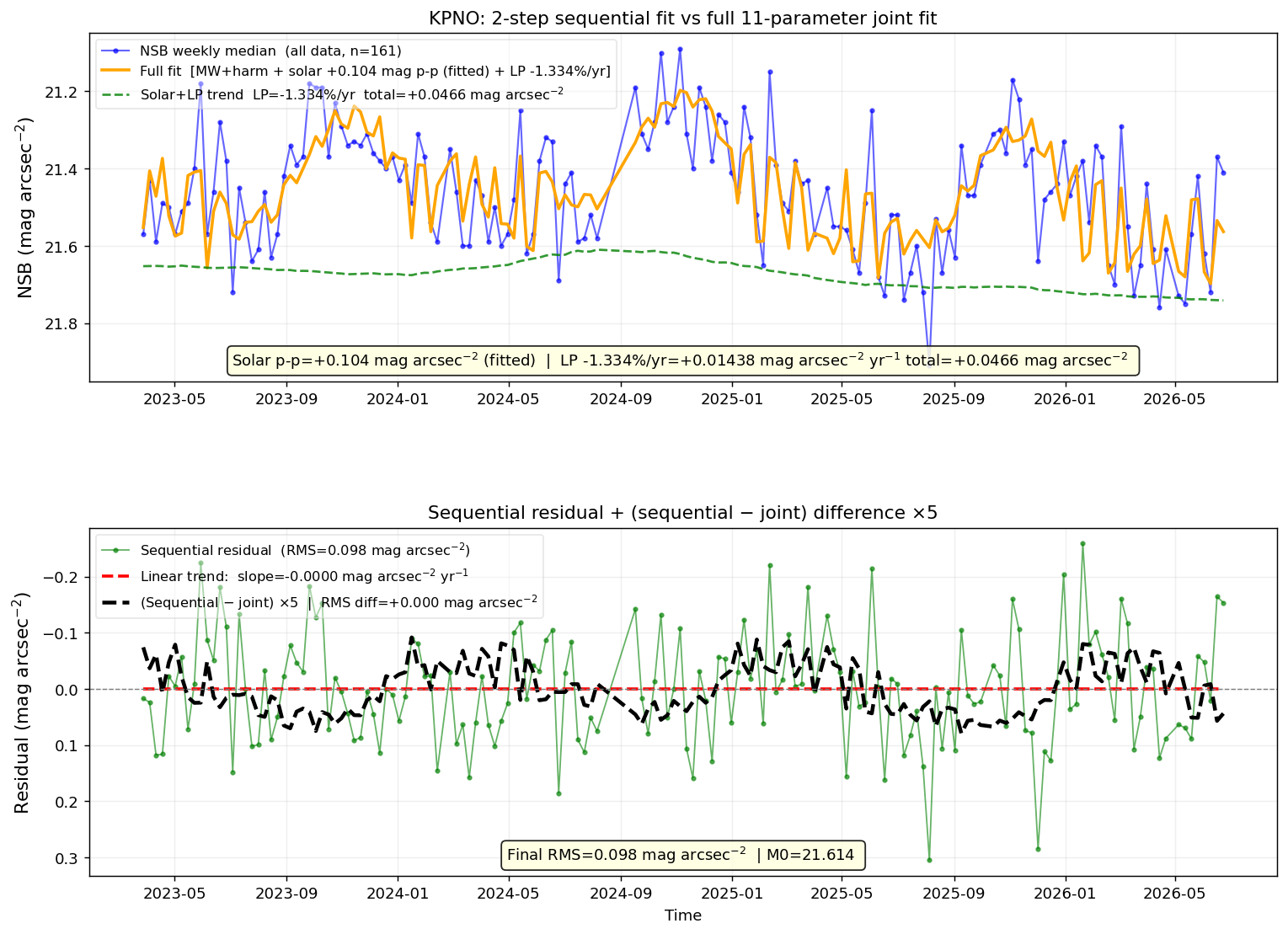}
\caption{As Figure~\ref{fig:tucson}, for Kitt Peak (DSN043-S), 2023-03
  to 2026-06. \label{fig:kpno}}
\end{figure*}

\begin{figure*}[htbp]
\centering
\includegraphics[width=0.85\textwidth]{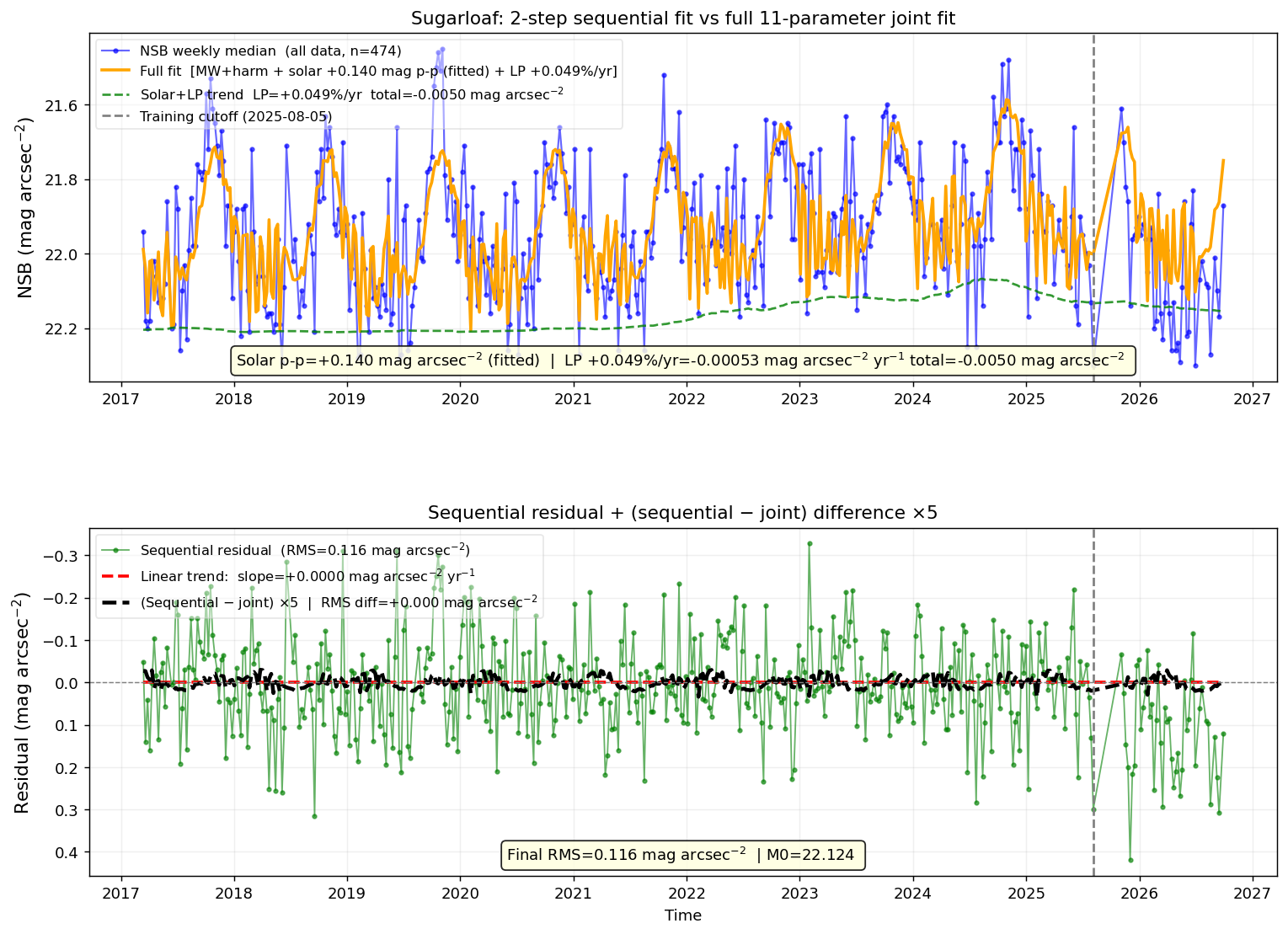}
\caption{As Figure~\ref{fig:tucson}, for Sugarloaf Mountain (DSN003-S),
  2017-03 to 2026-09; the dashed vertical line marks the end of the
  fitted window (2025-08-05). \label{fig:sugarloaf}}
\end{figure*}

\begin{figure*}[htbp]
\centering
\includegraphics[width=0.85\textwidth]{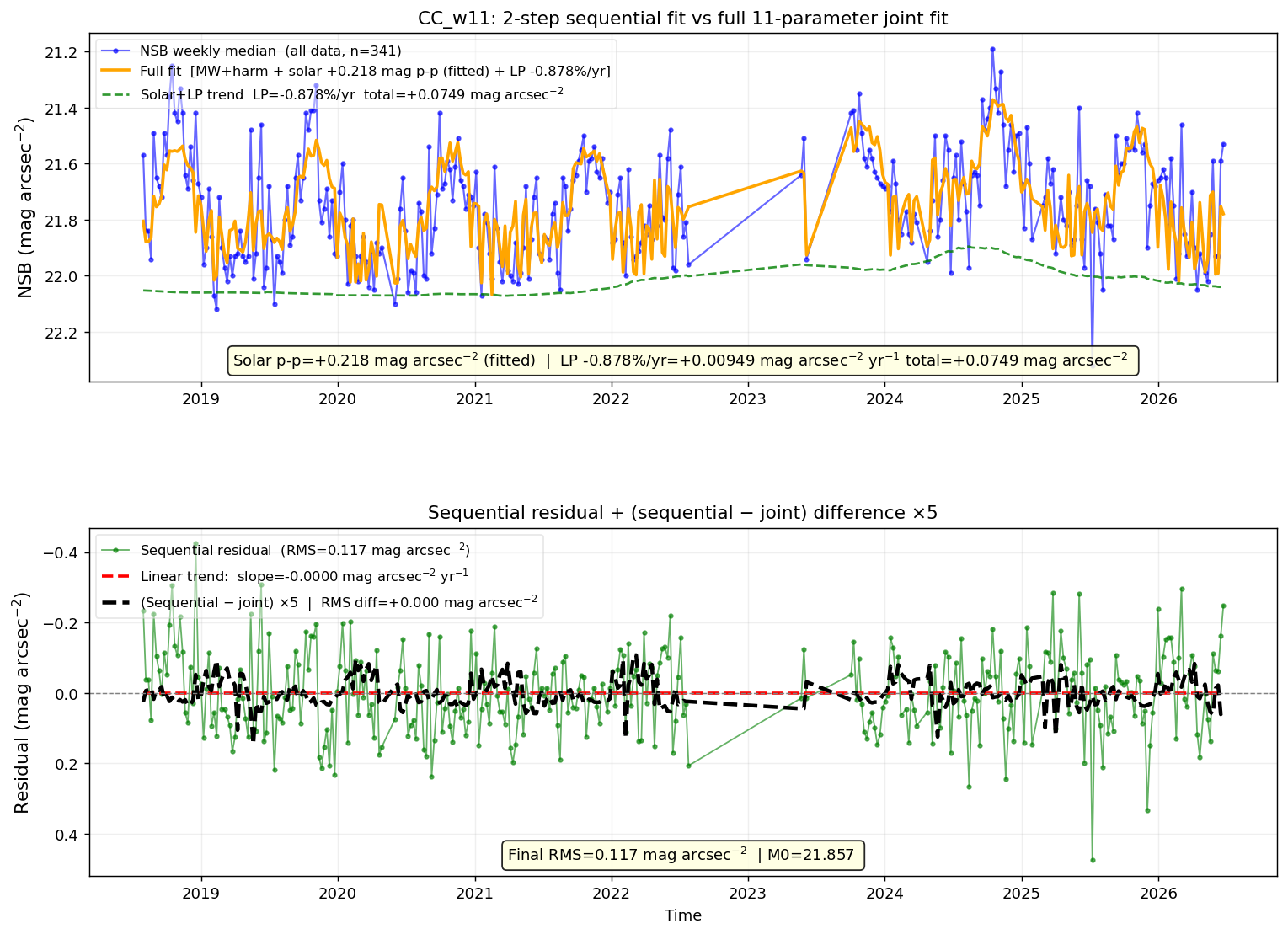}
\caption{As Figure~\ref{fig:tucson}, for Cosmic Campground (DSN035-S),
  2018-07 to 2026-06, with readings after the sensor replacement on
  2023-06-07 shifted by +0.11~\msq{} (Section~\ref{sec:results}).
  \label{fig:cosmic}}
\end{figure*}

\begin{figure*}[htbp]
\centering
\includegraphics[width=0.85\textwidth]{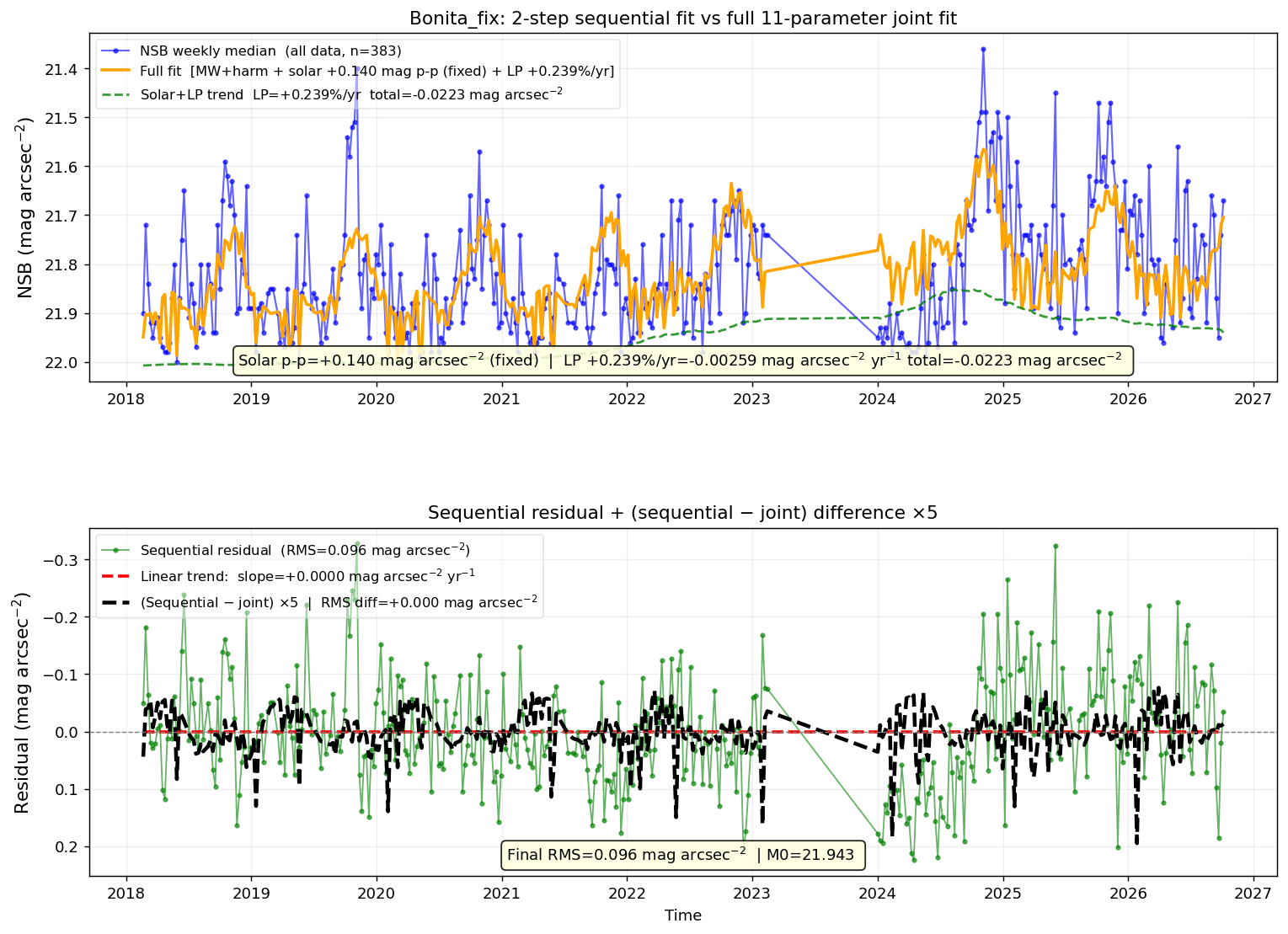}
\caption{As Figure~\ref{fig:tucson}, for Bonita (DSN042-S), 7~km from
  Sugarloaf, 2018-02 to 2026-10, with the solar term fixed at
  Sugarloaf's value (+0.097~mag per 100~sfu). \label{fig:bonita}}
\end{figure*}

\begin{figure*}[htbp]
\centering
\includegraphics[width=0.85\textwidth]{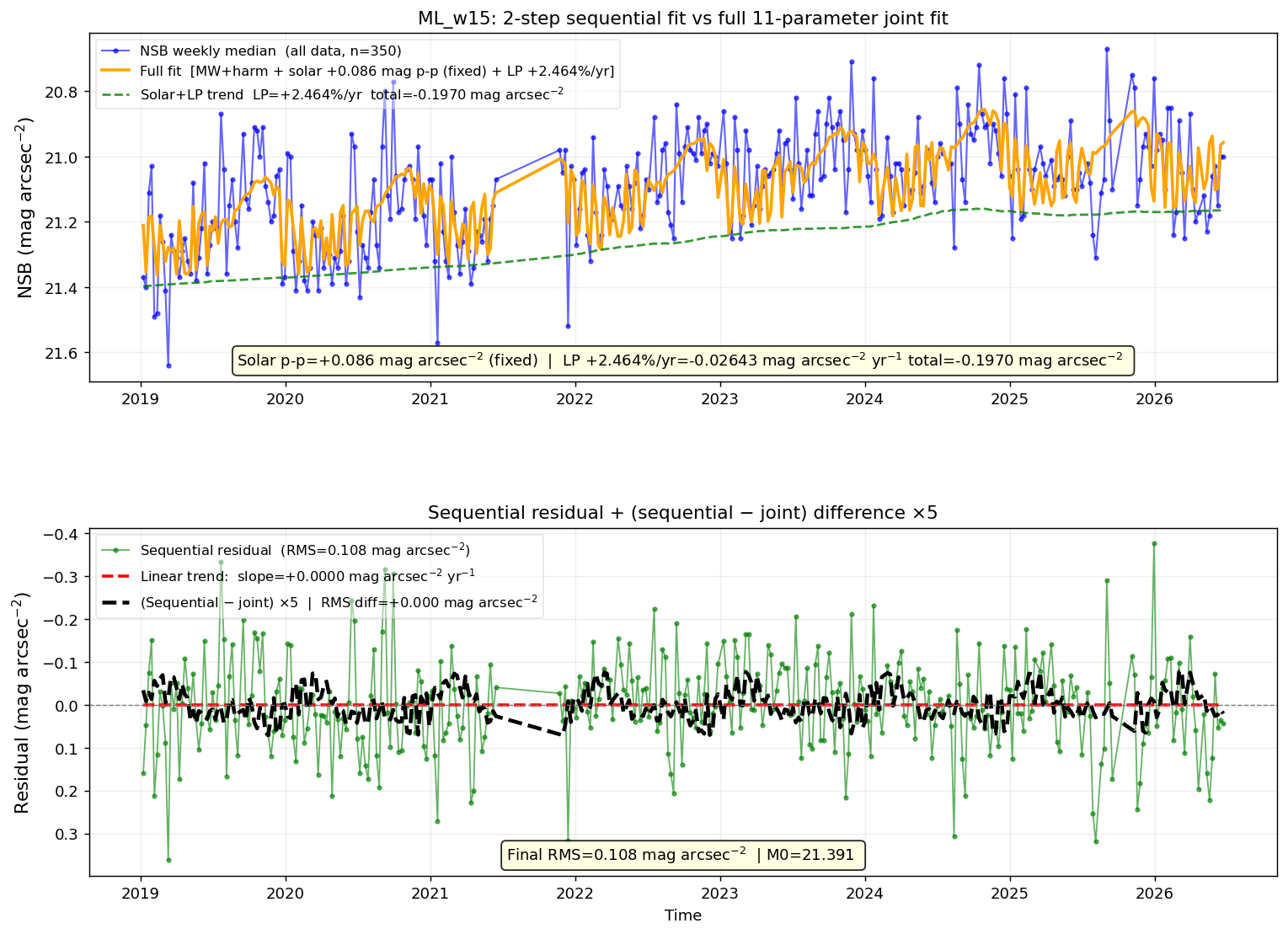}
\caption{As Figure~\ref{fig:tucson}, for Mt Lemmon (DSN019-S), 6~km
  from Mt Bigelow, 2019-01 to 2026-06, with the solar term fixed at
  +0.060~mag per 100~sfu. Readings after the sensor replacement on
  2025-09-21 are shifted by +0.15~\msq, the instrumental offset measured
  against Mt Bigelow (Section~\ref{sec:crosscheck}). \label{fig:lemmon}}
\end{figure*}

\section{Discussion} \label{sec:disc}

\subsection{Near and distant sites} \label{sec:neardist}

The data divide cleanly into stations that brighten at about
2--3\pyr{} and stations that do not change. The near group includes an
urban-fringe site and a mountain observatory 28~km from the city, 1800~m
above it, and their total-radiance trends agree. At 70~km, Kitt Peak
shows no brightening; its natural-sky terms are large, close to those at
the remote sites, consistent with a small artificial share of its zenith
brightness. The remote sites lie well beyond the reach of Tucson's and
Phoenix's light domes: Sugarloaf's modeled skyglow is dominated by
distant sources (Douglas/Agua Prieta, then Tucson, the latter partly
screened by the Rincon Mountains; Paper~I), and Cosmic's nearest
sizeable source is local (Morenci, 61~km away).

Converting total-radiance trends into growth rates of the artificial
component requires the artificial fraction $f$ of each station's zenith
brightness. Estimating $f$ from the difference between a station's
dark-NSB and that of the darkest station assumes the photometers share a
common zero point, which is not established for these units, and the
TESS-W passband differs from the SQM's. Section~\ref{sec:sat} gives an
estimate of $f$ that avoids these problems.

The solar terms give an independent check. The solar-cycle signal arises
mainly in the airglow, at 90--100~km, so its radiance should be nearly
the same across the network; in magnitudes, however, it is diluted by
artificial light, and a station whose zenith brightness has an
artificial fraction $f$ should show $S\approx(1-f)\,S_{\rm dark}$, where
$S_{\rm dark}$ is the coefficient at a site without artificial light.
The three distant stations give $+0.097\pm0.031$ (Sugarloaf),
$+0.125\pm0.050$ (Kitt Peak) and $+0.152\pm0.035$~mag per 100~sfu
(Cosmic Campground, with the offset of its sensor replacement removed),
consistent with one another within $1.2\sigma$. Taking Sugarloaf's
value, the artificial fractions of Section~\ref{sec:sat} predict +0.060
at Mt Bigelow ($f=0.38$) and +0.045 at Tucson ($f=0.54$). Mt Bigelow's
fitted $+0.082\pm0.026$ agrees within $0.9\sigma$ and Tucson's
$+0.014\pm0.025$ within $1.2\sigma$. The TESS-W passband, redder than
the SQM's, gives less weight to the O\,{\sc i} 557.7~nm and Na\,D
airglow lines that vary most with the solar cycle, which would lower
Tucson's coefficient further. The solar terms therefore support the
artificial fractions derived from the satellite trends. Fixing the solar
terms at these predicted values gives $2.1\pm0.5$\pyr{} at Mt Bigelow
over 2022--2026 ($2.0\pm0.5$\pyr{} with the solar term free) and
$2.5\pm0.5$\pyr{} at Tucson over 2022--2026 ($2.8\pm0.6$\pyr{} with the
solar term at its full-record value), a near-station mean of
$2.3\pm0.4$\pyr. The artificial fractions implied by these trends, 0.38
and 0.47, predict solar terms within 0.006~mag per 100~sfu of the values
assumed, so the constrained solution is self-consistent. Over Tucson's
full record (2019-08 to 2026-02) the constrained fit gives
$1.3\pm0.3$\pyr, against $1.9\pm0.5$\pyr{} with the solar term free;
split at 2022-01, it gives $1.7\pm1.6$ and $2.5\pm0.5$\pyr, so the TESS
record still cannot establish the acceleration seen by VIIRS-DNB on its
own. The trends themselves do not depend on the choice of solar index,
and geomagnetic activity has no measurable effect on them
(Section~\ref{sec:method}).

\subsection{Comparison with satellite data} \label{sec:sat}

\begin{figure*}[htbp]
\centering
\includegraphics[width=0.8\textwidth]{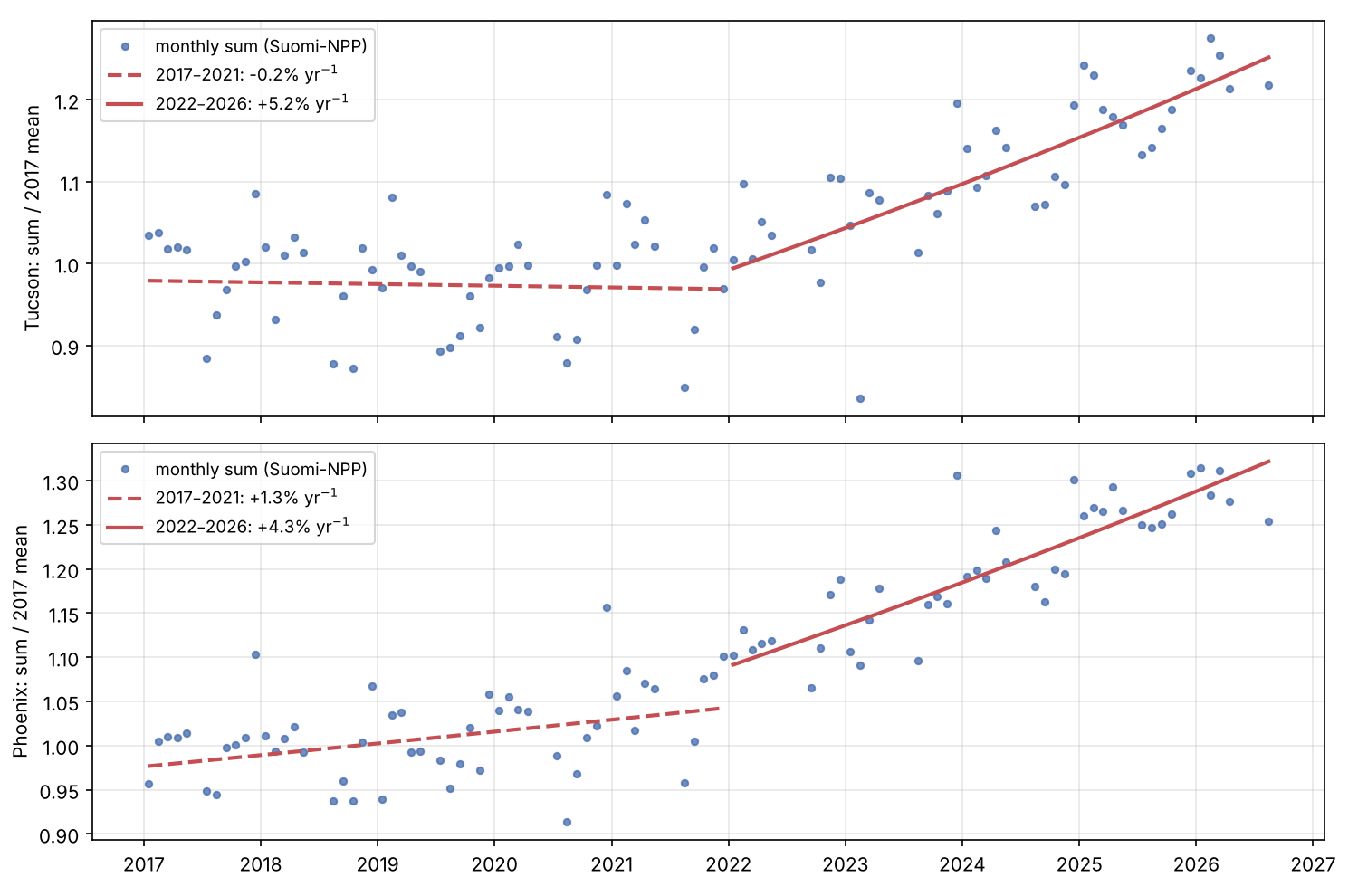}
\caption{Summed VIIRS-DNB radiance for the Tucson (top) and Phoenix
  (bottom) regions, relative to the 2017 mean, with separate trend fits
  for 2017--2021 (dashed) and 2022--2026 (solid); the fitted seasonal
  terms are not shown. \label{fig:viirs}}
\end{figure*}

We summed the Earth Observation Group monthly cloud-free VIIRS-DNB
composites \citep{eog} (Suomi-NPP, 2017-01 to 2026-08), retrieved through
Radiance Light Trends \citep[RLT;][]{rlt}, over fixed regions covering
the Tucson (2735 pixels) and Phoenix (20,931 pixels) metropolitan areas
(Appendix~\ref{app:regions}). RLT sums agree with sums we computed from
the EOG v1.0 monthly files over the same polygons to 1.3--1.8\%, with no
significant drift over 2017--2026; at these latitudes the
stray-light-corrected (vcmslcfg) and uncorrected (vcmcfg) composites
differ by less than 2\% even in June. Summer months without a composite
are missing. RLT fills two further gaps in the Suomi-NPP series with
NOAA-20 (2022-08) and NOAA-21 (2025-11) composites \citep{cao2018}; we
exclude these (Section~\ref{sec:quality}), leaving 95 Suomi-NPP months.
We fitted the logarithm of each monthly sum with a linear trend and
annual and semi-annual harmonics, with $1\sigma$ errors from a circular
block bootstrap (6-month blocks; robust $\sigma$ from the median
absolute deviation, because resamples of the shortest windows are
heavy-tailed). Table~\ref{tab:viirs} and Figure~\ref{fig:viirs} give the
results.

\begin{deluxetable}{lcc}
\tablecaption{Growth of summed VIIRS-DNB radiance (Suomi-NPP monthly
  composites), $1\sigma$ errors from a block bootstrap. \label{tab:viirs}}
\tablehead{\colhead{Window} & \colhead{Tucson region} &
  \colhead{Phoenix region} \\
  \colhead{} & \colhead{(\pyr)} & \colhead{(\pyr)}}
\startdata
2017-01 -- 2026-08 & $+2.5\pm0.4$ & $+3.3\pm0.3$ \\
2017-01 -- 2021-12 & $-0.2\pm0.4$ & $+1.3\pm0.4$ \\
2022-01 -- 2026-08 & $+5.2\pm0.6$ & $+4.3\pm0.3$ \\
2019-08 -- 2026-02 (Tucson TESS record) & $+4.0\pm0.3$ & $+4.3\pm0.2$ \\
2022-03 -- 2026-06 (Mt Bigelow record) & $+5.4\pm0.8$ & $+4.4\pm0.3$ \\
2023-03 -- 2026-06 (Kitt Peak record) & $+4.6\pm0.4$ & $+4.0\pm0.4$ \\
\enddata
\end{deluxetable}

Both regions accelerate around 2022. Tucson radiance was flat over
2017--2021 ($-0.2\pm0.4$\pyr) and grew by $5.2\pm0.6$\pyr{} over
2022--2026, a 26\% increase; Phoenix grew by $1.3\pm0.4$\pyr{} and then
$4.3\pm0.3$\pyr. Over the same window the zenith near Tucson brightened
at about half the satellite rate.

If the artificial component of a station's zenith brightness grows at
the rate of the regional upward radiance, the station's total-radiance
trend is $f$ times the satellite trend, and their ratio estimates $f$
directly, independent of photometer zero points and passbands. Over
2022--2026, the ratio to the Tucson VIIRS-DNB rate over each station's
window is $0.54\pm0.13$ for Tucson and $0.38\pm0.11$ for Mt Bigelow. At
Kitt Peak, against the Tucson VIIRS-DNB rate over the same 2023-03 to
2026-06 window ($+4.6\pm0.4$\pyr), the ratio is $-0.29\pm0.24$,
consistent with a small artificial share ($f<0.2$ at $2\sigma$). With
NOAA-20 rates (Section~\ref{sec:quality}) the Tucson and Mt Bigelow
ratios rise to about 0.75 and 0.55; the choice of satellite is the
largest systematic uncertainty in $f$. At Sugarloaf, Paper~I's
propagation model gives $f\approx0.03$, which predicts about
+0.15\pyr, consistent with the observed $+0.05\pm0.54$\pyr.

Two caveats apply. VIIRS-DNB is insensitive below about 500~nm and
misses much of the blue emission of white LEDs; assuming conversion to
LED lighting continued over 2022--2026, the true growth of artificial
light exceeds the VIIRS-DNB rate, and the ratios overestimate $f$. The
ratio also assumes that each station sees the same mix of sources as the
satellite region; Kitt Peak, which sees both Tucson and Phoenix, shows
how much that choice matters.

\subsection{VIIRS-DNB data quality and seasonal signals}
\label{sec:quality}

\begin{figure*}[htbp]
\centering
\includegraphics[width=\textwidth]{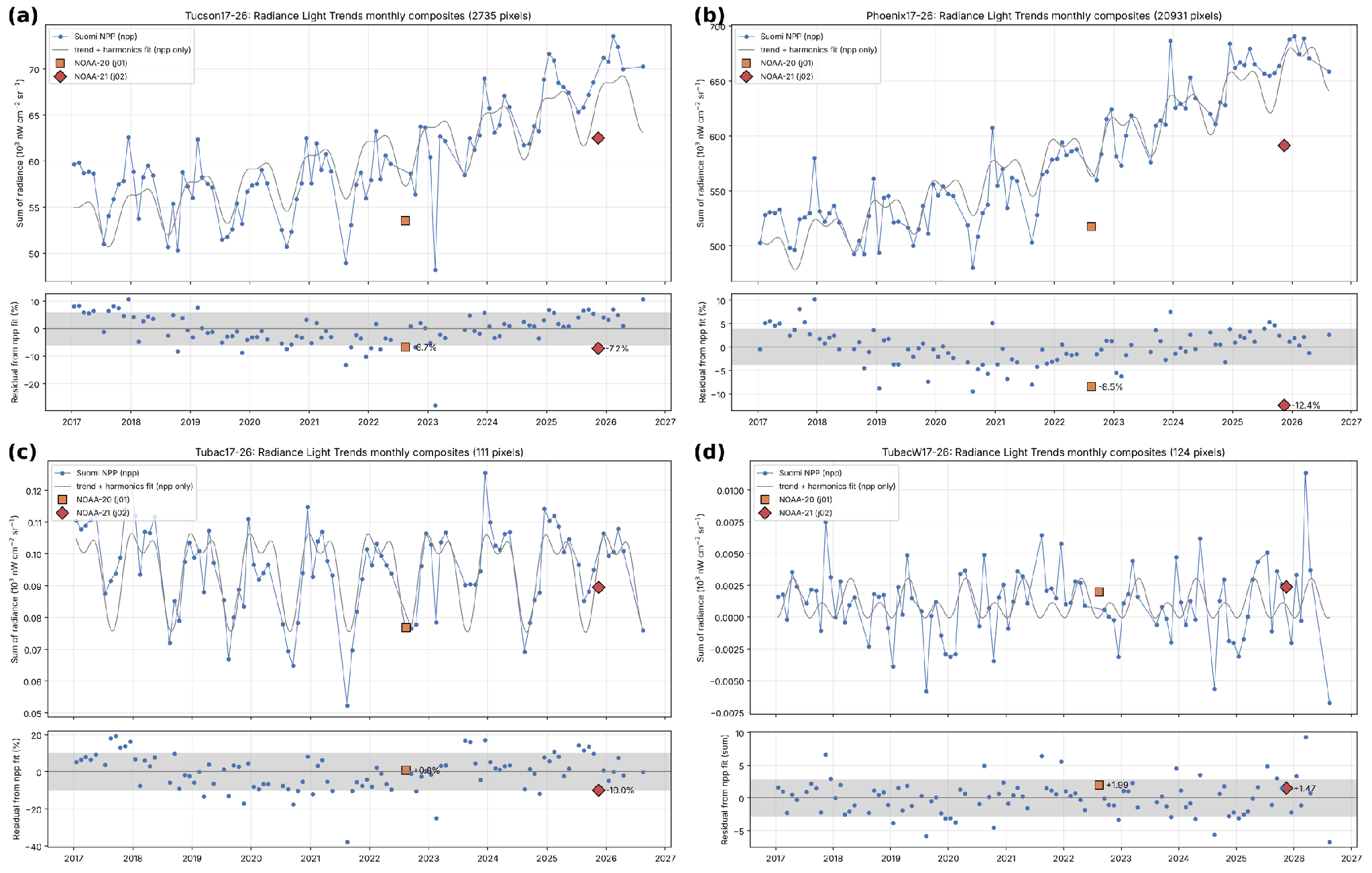}
\caption{RLT monthly sums for (a) Tucson, (b) Phoenix, (c) Tubac and
  (d) a dark reference region west of Tubac (124 pixels, 23~km$^2$, a
  $2.9\times10.3$~km strip centred at 31.602$^\circ$N, 111.116$^\circ$W,
  6.7~km from Tubac). Suomi-NPP months (blue) are fitted with a linear
  trend and annual and semi-annual harmonics (grey; log scale, except in
  (d), where some sums are negative and the fit is linear). The NOAA-20
  (square) and NOAA-21 (diamond) months that RLT uses to fill gaps are
  not fitted; the lower panels give residuals from the Suomi-NPP model,
  with the shaded band showing its RMS. \label{fig:rlt}}
\end{figure*}

\begin{figure*}[htbp]
\centering
\includegraphics[width=0.8\textwidth]{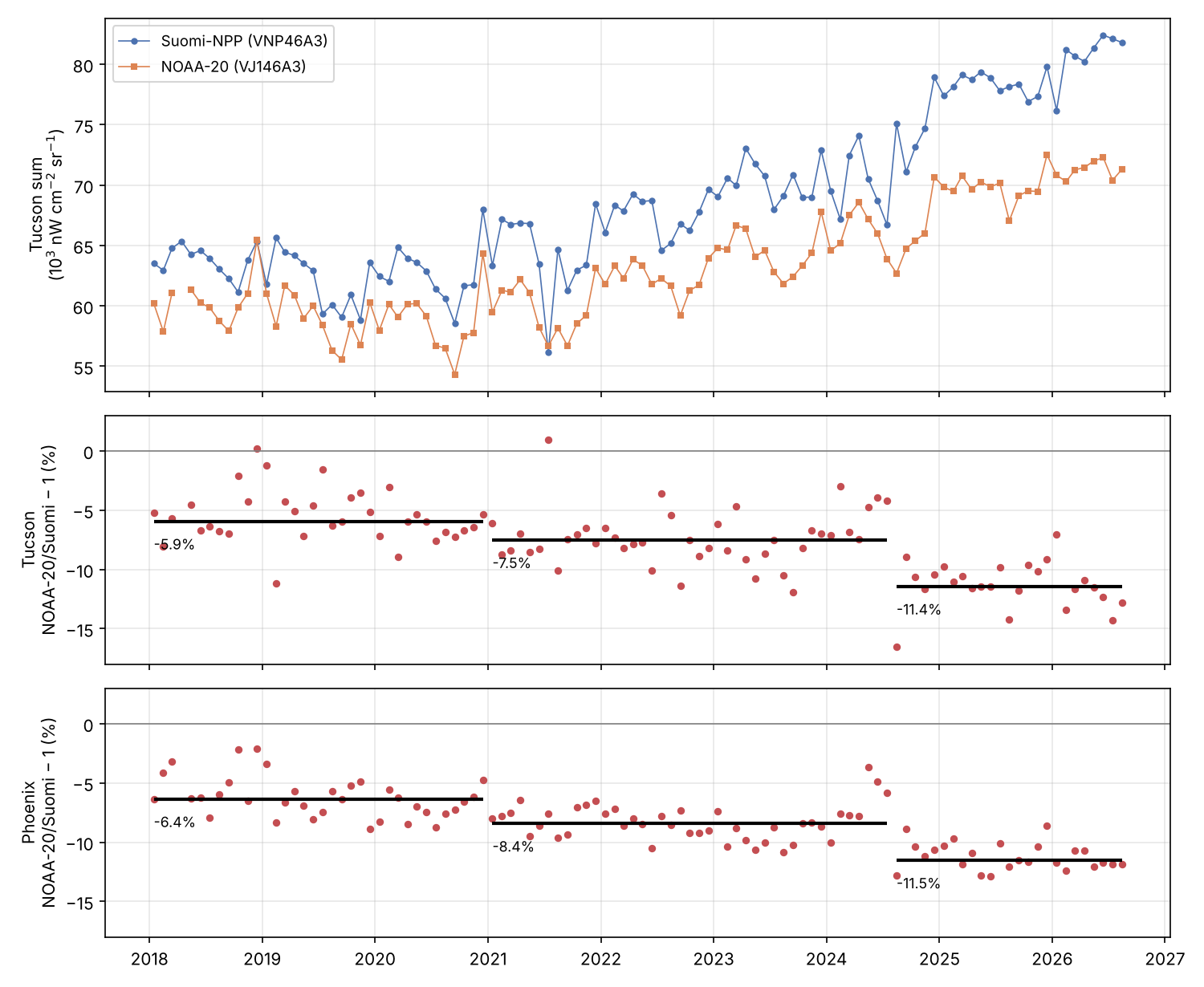}
\caption{Black Marble monthly composites (AllAngle\_Composite\_Snow\_Free,
  good-quality pixels) for Suomi-NPP (VNP46A3) and NOAA-20 (VJ146A3).
  Top: summed radiance over the Tucson region. Middle and bottom:
  NOAA-20/Suomi-NPP~$-$~1 for Tucson and Phoenix; horizontal bars give
  the medians over 2018--2020, 2021-01 to 2024-07 and 2024-08 to
  2026-08. \label{fig:bm}}
\end{figure*}

Figure~\ref{fig:rlt} shows the two fill-in months against a model fitted
to the Suomi-NPP months alone. Both read low in both cities: NOAA-20 by
6.7\% (Tucson, $1.1\sigma$) and 8.5\% (Phoenix, $2.2\sigma$), NOAA-21
by 7.2\% ($1.2\sigma$) and 12.4\% ($3.3\sigma$), where $\sigma$ is the
RMS scatter of the Suomi-NPP months about the model (5.9\% and 3.8\%).
Over the dark reference region both fill-in months lie within the noise,
so the deficit is not an additive offset but a difference in the
response to artificial light. Two months per satellite cannot separate a
calibration offset from an anomaly in the months concerned, in which the
Suomi-NPP composite failed. Including the two months lowers the rates in
Table~\ref{tab:viirs} by up to 0.6\pyr{} in the shortest window, so we
exclude them; and the offset matters for continuing these series:
Suomi-NPP data delivery ends on 2026 November 1, and an uncorrected step
of $-8$ to $-12$\% on switching to NOAA-20 or NOAA-21 would cancel three
to five years of growth at the rates of Table~\ref{tab:viirs}. The NASA
Black Marble monthly products (VNP46A3 and VJ146A3; \citealt{roman2018}),
processed identically for both satellites, confirm the offset over the
full 2018--2026 overlap: summed over the same polygons, NOAA-20 reads
7.5\% (Tucson) and 8.3\% (Phoenix) below Suomi-NPP (medians over 103
months), and the ratio declines by 0.8--0.9\pyr. Fitting a step as well,
both cities independently place it at 2024-08 ($-3.4\pm1.3$\% and
$-1.8\pm1.1$\%), leaving a drift of $-0.4$ to $-0.6$\pyr. Comparison
with the EOG Suomi-NPP series shows that the step lies in the Black
Marble Suomi-NPP product, not in the EOG series used here. In Black
Marble, NOAA-20 grows more slowly than Suomi-NPP in every window: over
2022--2026 by $3.6\pm0.2$ against $4.9\pm0.4$\pyr{} (Tucson) and
$3.8\pm0.2$ against $4.7\pm0.4$\pyr{} (Phoenix). Both satellites show
the acceleration after 2021. Figure~\ref{fig:bm} shows that the ratio is
described equally well by two steps, near the start of 2021 and at
2024-08, with little change in between: NOAA-20 reads 5.9, 7.5 and
11.4\% below Suomi-NPP in Tucson, and 6.4, 8.4 and 11.5\% in Phoenix,
over 2018--2020, 2021-01 to 2024-07 and 2024-08 to 2026-08. Relative to
the EOG Suomi-NPP series, the Black Marble Suomi-NPP and NOAA-20 series
shift by similar amounts in opposite directions at both steps (about
1.5\% each), so these data cannot assign the change to one satellite.
The overall low reading of NOAA-20 agrees with the $\sim$5\% low bias of
its DNB found from moonlight reflected by deep convective clouds
\citep{cao2019}. In addition, degradation of the Suomi-NPP telescope
mirrors shifted the DNB's relative spectral response toward shorter
wavelengths early in the mission \citep{chen2021}, whereas that of
NOAA-20 has remained stable, and NOAA-20 records LED lighting about 6\%
fainter than Suomi-NPP \citep{cao2018}. The VIIRS-DNB calibration
corrects the mean radiometric effect of DNB degradation
\citep{chen2021}, but wavelength-dependent calibration uncertainty is
likely greater toward the short-wavelength edge of the DNB, particularly
below $\sim$0.6~$\mu$m, where white LEDs emit much of their light. As
LED lighting spreads, a bluer Suomi-NPP response would register faster
growth than NOAA-20 even if both calibrations were stable. We therefore
treat the difference between the two satellites' rates, about
1\pyr, as a systematic uncertainty in the VIIRS-DNB trends.

Tubac, a small town about 70~km south of Tucson and an International
Dark Sky Community since 2024, shows no net growth over 2017--2026
($-0.1\pm0.7$\pyr), in contrast with both metropolitan regions. Its
record is not flat, however: radiance fell over 2017--2021
($-4.5\pm1.2$\pyr, possibly due to lighting retrofits) and has risen
($+1.7\pm1.2$\pyr{} over 2022--2026). Its summed radiance is small
(about 0.9~nW\,cm$^{-2}$\,sr$^{-1}$ per pixel over 111 pixels), so we
checked the background in an unlit region of similar size 6.7~km to the
west (Figure~\ref{fig:rlt}d): over 95 months it sums to $1.1\pm0.3$
(mean and standard error; month-to-month scatter 2.9), about 1\% of
Tubac's sum of about 100, with no trend. The EOG composites are
therefore already background-subtracted to well within the precision
needed here, and Tubac's trends reflect its lighting.

\begin{figure*}[htbp]
\centering
\includegraphics[width=\textwidth]{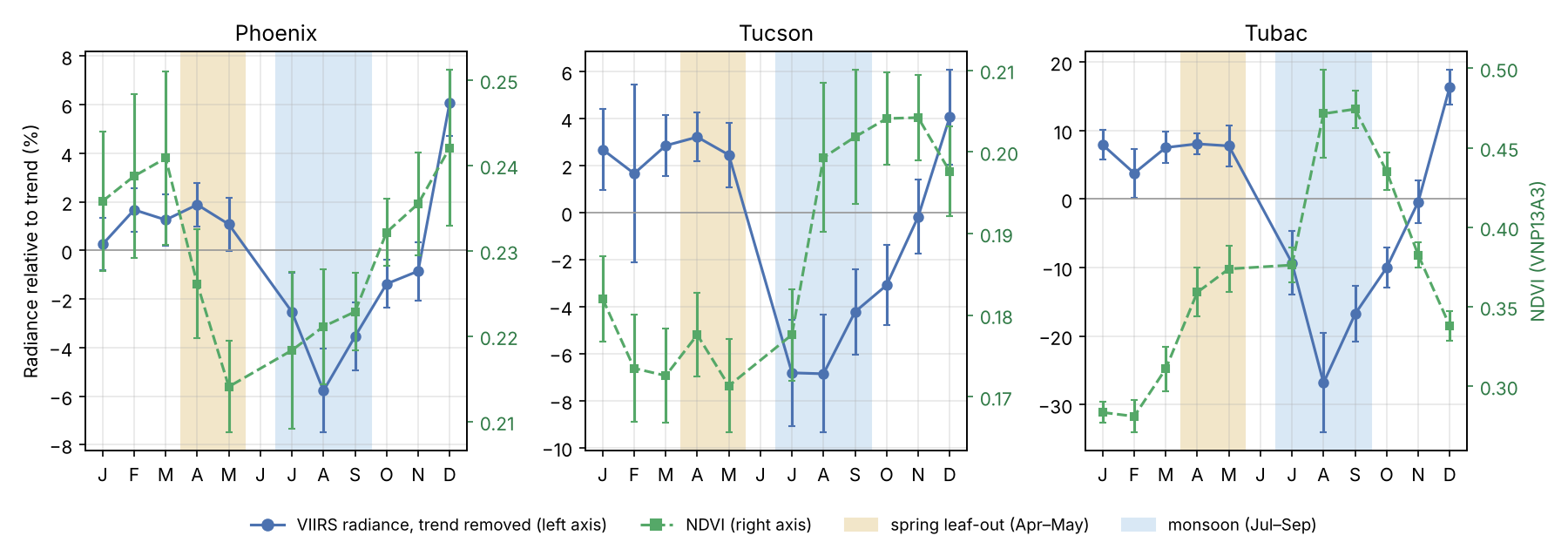}
\caption{Mean VIIRS-DNB radiance relative to the fitted linear trend
  (blue, left axis) and mean VIIRS-DNB NDVI (VNP13A3; green, right axis)
  by calendar month for Phoenix, Tucson and Tubac, 2017--2026; error
  bars are standard errors of the monthly means. June is missing from
  the RLT series. Shading marks the spring leaf-out (April--May) and the
  monsoon (July--September). In Tubac, NDVI rises in spring without any
  change in radiance; the radiance minimum coincides with the monsoon.
  \label{fig:ndvi}}
\end{figure*}

All three lit regions show a seasonal cycle with its minimum in August
and higher values from December to April. Its fitted peak-to-peak
amplitude increases from 8\% in Phoenix to 11\% in Tucson and 41\% in
Tubac. \citet{levin2017} found that the seasonal variation of the
VIIRS-DNB monthly composites across North America correlates with snow
cover, vegetation (NDVI) and albedo, most strongly in the urban
northeastern United States. In southern Arizona, without snow, a summer
minimum is consistent with shielding by foliage and lower ground albedo
during the monsoon green-up, and also with reduced atmospheric
transmission in the humid, dusty monsoon months. The increase in
amplitude from Phoenix to Tubac, whose lights lie largely within
riparian woodland, suggests a role for foliage. Several December values
stand above the fitted cycle in Tucson and Phoenix (2017, 2020, 2023);
\citet{roman2015} found that holiday lighting brightens US suburbs by
30--50\% and city centres by 20--30\% between Black Friday and New Year
in daily VIIRS-DNB data, which a monthly composite would dilute. The
VIIRS-DNB 1-km monthly vegetation index (VNP13A3; \citealt{vermote2023})
averaged over the same regions tests the foliage interpretation
(Figure~\ref{fig:ndvi}). After the linear trend is removed, monthly
radiance anticorrelates with NDVI in Tubac ($r=-0.65$;
$d\ln R/d\,{\rm NDVI}=-1.3\pm0.2$), weakly in Tucson ($r=-0.28$) and not
at all in Phoenix ($r=-0.04$), where NDVI varies little (0.20--0.27). In
Tubac, however, NDVI rises from 0.28 in January to 0.37 in April--May
with the riparian leaf-out while radiance is unchanged (about +8\%
relative to the trend in both), and the deficit appears only with the
monsoon ($-27$\% in August, when NDVI reaches 0.47). Foliage alone
therefore does not set the cycle: the minimum follows the monsoon, which
brings both green-up and humid, hazy air, and annual and semi-annual
harmonics fit the radiance better than NDVI does (RMS 9.9\% against
11.6\% in Tubac). December lies above both models by 6\% in Phoenix,
3--6\% in Tucson and 12--15\% in Tubac, consistent with holiday
lighting.

\subsection{Cross-checking single-sensor trends} \label{sec:crosscheck}

\begin{figure*}[htbp]
\centering
\includegraphics[width=0.8\textwidth]{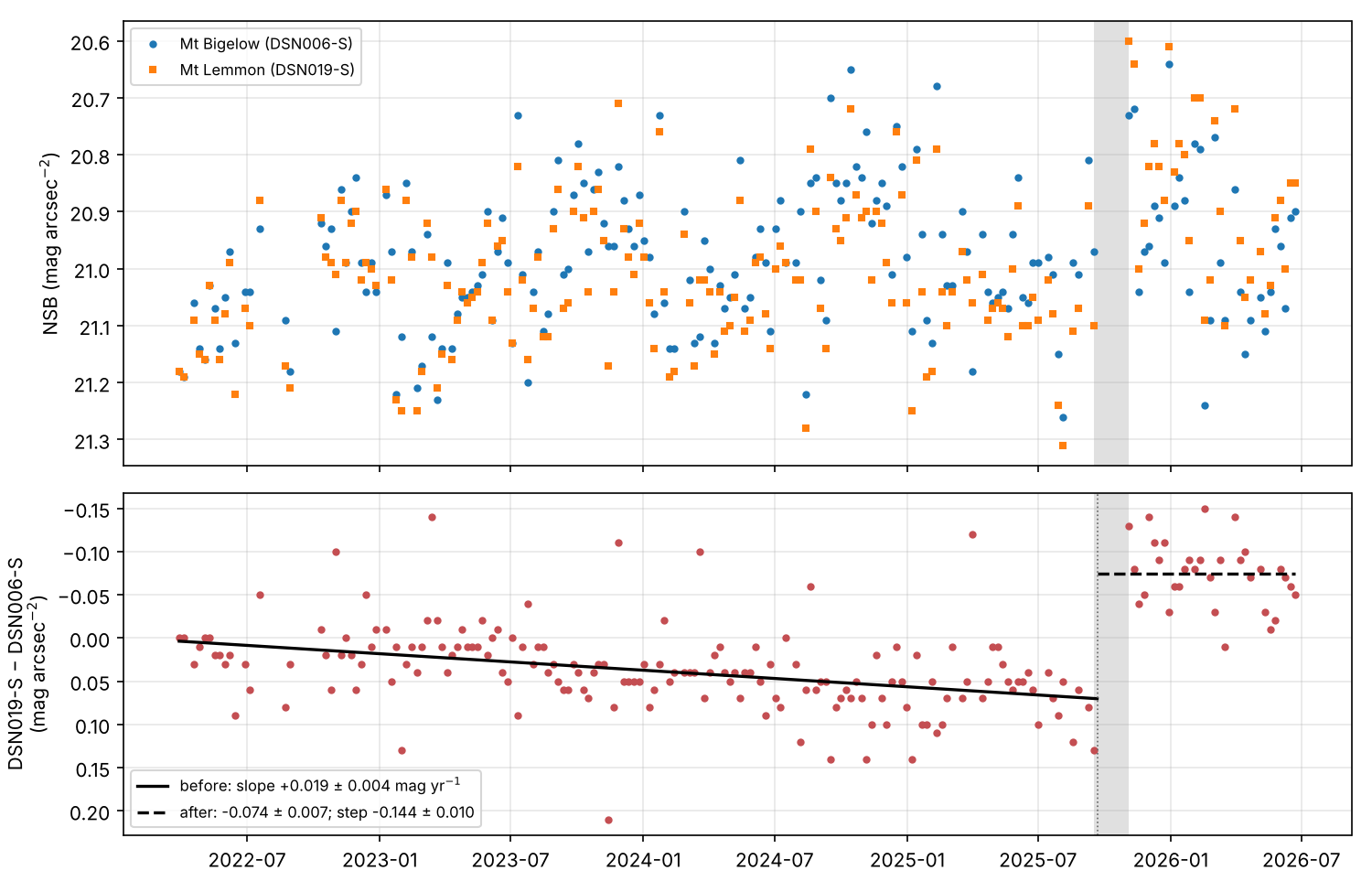}
\caption{Mt Lemmon (DSN019-S) and Mt Bigelow (DSN006-S), 6~km apart,
  over their common interval, 2022-03 to 2026-06. Top: weekly median
  zenith NSB. Bottom: weekly difference DSN019-S~$-$~DSN006-S; the solid
  line is a linear fit before the sensor replacement on 2025-09-21 and
  the dashed line the mean after it; the replacement falls in a gap in
  the DSN019-S record (shaded). \label{fig:lemmonbig}}
\end{figure*}

The Mt Lemmon SQM (DSN019-S), 6~km from Mt Bigelow, provides a check of
the near stations, with a record from 2019-01 to 2026-06, three years
longer than Mt Bigelow's. Its sensor was replaced on 2025-09-21 (serial
4387 by serial 8108, with light-calibration offsets of 19.93 and
19.96~mag; A.~Grauer and H.~Gr\"oller, priv.\ comm.), and
Figure~\ref{fig:lemmonbig} shows the effect. Over their common interval,
2022-03 to 2026-06, the weekly difference DSN019-S~$-$~DSN006-S drifts
slowly before the replacement ($+0.019\pm0.004$~\msq\,yr$^{-1}$, the old
unit reading progressively fainter); across the replacement, which
falls in a seven-week gap in the DSN019-S record, it drops by
$0.144\pm0.010$~\msq{} relative to the extrapolated drift and stays
there. Because neither the sensor nor the processing at Mt Bigelow
changed, this step arises from DSN019-S alone. The same comparison at
twilight, where the sky at a fixed solar depression of $6^\circ$ is lit
by the Sun and cancels between the two sites
(Section~\ref{sec:limits}), gives a step of $-0.160\pm0.022$~mag, so the
step is instrumental and the same at both sky brightnesses. UDM corrects
for the transmission of the protective window by lowering the meter's
light-calibration offset, typically by 0.11~mag
\citep[][\S~9.1.2]{unihedron2026}, but neither unit's factory
calibration was changed (priv.\ comm.). The step therefore reflects the
calibration difference between the two units, which Unihedron gives as
about $\pm0.1$~mag, together with any ageing of the old unit, which read
progressively fainter before the replacement. Fitted as one continuous
record, DSN019-S therefore gives a fast trend ($+4.3\pm1.1$\pyr) and a
solar term near zero ($+0.006\pm0.046$~mag per 100~sfu), because the
step brightens the sky just as the solar flux declines from its maximum.
Allowing for the step removes both problems. Fitted jointly with the
solar and trend terms, the step comes out at $-0.16$~mag with the solar
term free and $-0.12$~mag with the solar term fixed at the value
predicted from Mt Bigelow's artificial fraction,
$(1-0.38)\times0.097=+0.060$~mag per 100~sfu
(Section~\ref{sec:neardist}); the free solar term, $+0.118\pm0.053$~mag
per 100~sfu, is consistent with Sugarloaf's but strongly correlated with
the trend ($-0.93$). We therefore fix the solar term at +0.060~mag per
100~sfu and the step at $-0.15$~mag, the weighted mean of the night-time
and twilight measurements. DSN019-S then brightens by $2.5\pm0.4$\pyr{}
over 2019--2026 ($0.20\pm0.03$~mag over 7.5~yr;
Figure~\ref{fig:lemmon}), comparable with Tucson ($1.9\pm0.6$\pyr,
2019--2026). Over 2022--2026 it gives $0.7\pm0.4$\pyr, against
$2.0\pm0.5$\pyr{} at Mt Bigelow (a difference of $1.3\pm0.7$\pyr,
$1.9\sigma$). The difference matches the slow drift of DSN019-S relative
to DSN006-S before the replacement ($+0.019\pm0.004$~\msq\,yr$^{-1}$,
about 1.8\pyr; Figure~\ref{fig:lemmonbig}). The twilight comparison
shows no such drift ($+0.002\pm0.005$~mag\,yr$^{-1}$ over 2022-04 to
2025-09), so it is not the loss of responsivity with age found in SQMs
exposed outdoors \citep{fiorentin2025}, which would affect twilight and
night alike. It is either an instrumental effect confined to faint
skies, such as a drift in the temperature compensation of the old unit
(its dark calibration, a dark period of 245~s, makes the dark count
about 1\% of the night-sky signal, too little to produce the drift even
if it were wrong by a factor of several), or a real difference, the sky
at Mt Bigelow brightening faster than at Mt Lemmon, 6~km away. The Mt
Lemmon record thus confirms brightening near Tucson over 2019--2026, but
cannot by itself fix its rate after 2022.

At Sugarloaf the check passes. Bonita (DSN042-S), 7~km away and 520~m
lower, brightens by $+1.0\pm0.55$\pyr{} with the solar term free; its
solar term ($+0.037\pm0.046$~mag per 100~sfu) is lower than Sugarloaf's
but consistent with it, and the two terms are strongly correlated
($-0.84$). With the solar term fixed at Sugarloaf's value, as
appropriate for two sites under the same sky, Bonita gives
$+0.24\pm0.33$\pyr{} ($0.02\pm0.03$~mag over 8.6~yr;
Figure~\ref{fig:bonita}). Both values agree with Sugarloaf's
$+0.05\pm0.54$\pyr, so the remote null result does not rest on a single
instrument.

\subsection{Limitations} \label{sec:limits}

\begin{itemize}
\item Records near Tucson are 4.1--6.6 years long and Kitt Peak's only
  3.2 years; the solar term must be modeled, and the full Tucson,
  Sugarloaf and Cosmic records begin near solar minimum.

\item A linear trend is assumed within each window. VIIRS-DNB shows an
  acceleration around 2022; the Tucson record is consistent with it, but
  the Mt Bigelow and Kitt Peak records begin in 2022--2023 and cannot
  test it.

\item The bootstrap mean differs from the fitted slope by up to
  $0.5\sigma$ at some stations; the quoted errors should be treated as
  approximate.

\item Long-term photometric stability of individual units has not been
  verified independently, except through the Bonita--Sugarloaf and Mt
  Lemmon--Mt Bigelow comparisons; the latter, and the 2023 replacement
  at Cosmic Campground ($-0.12$~mag), show that replacing a sensor can
  introduce a step of more than 0.1~mag, which must be known and
  modeled; neither step arises from a change in processing, since no
  unit's factory calibration was changed, so calibration differences of
  0.1--0.15~mag between units are the main risk at a replacement, as the
  0.11~mag difference between the two current units at Cosmic Campground
  confirms; the light-calibration offsets of the units used here,
  19.83--19.96~mag, are factory values and do not predict the size or
  sign of either step; each unit's calibration constants should be
  recorded at installation, and a replacement should run alongside its
  predecessor where possible. Kitt Peak's slight negative trend
  ($1.2\sigma$) could reflect slow soiling or ageing of the sensor.
  \citet{fiorentin2025} measured losses of SQM responsivity, largest in
  the blue, equivalent to 5--31~mmag\,arcsec$^{-2}$\,yr$^{-1}$ after 6--9
  years outdoors, larger at higher altitude; ageing of this kind makes a
  sensor read fainter over time, so it would lead us to underestimate
  brightening. A linear ageing term cannot be separated from the trend
  within one record; it must be constrained independently, for example
  from the NSB at a fixed solar depression in clear twilights or from a
  neighboring sensor. We combined the two for Mt Lemmon and Mt Bigelow:
  at a solar depression of $6^\circ$, read from a quadratic fit to each
  clear twilight, the difference between the two sensors shows no drift
  over 2022--2025 ($+2\pm5$~mmag\,yr$^{-1}$), so neither ages relative
  to the other at that level. Single sensors show twilight trends of +22
  to +44~mmag\,yr$^{-1}$ (Mt Bigelow, Cosmic Campground and Sugarloaf),
  similar at sites up to 200~km apart and therefore probably
  atmospheric; because the twilight sky is bluer than the night sky,
  they bound the effect of any ageing on the night-time trends from
  above. The twilight analysis also revealed logger clock errors of up
  to 7~min at two stations, which we correct from the asymmetry between
  evening and morning twilights; such errors have no measurable effect
  on weekly night-time medians.
\end{itemize}

\section{Conclusions} \label{sec:concl}

Over 2022--2026, the sky near zenith within 30~km of Tucson brightened
at $2.4\pm0.4$\pyr{} in total radiance, consistently at an urban-fringe
site and a mountain observatory, whereas stations at 70--234~km,
including Kitt Peak, show no change at the $\pm0.4$\pyr{} level. Over
the same period, VIIRS-DNB radiance from Tucson and Phoenix grew about
twice as fast, 4.3--5.2\pyr{} (Suomi-NPP; about 1\pyr{} less in
NOAA-20), after an apparent acceleration around 2022; the ratio implies
that artificial light makes up roughly half of the zenith brightness at
the near stations. A Mt Lemmon sensor 6~km from Mt Bigelow agrees with
the near stations ($2.5\pm0.4$\pyr{} over 2019--2026) once the offset of
a 2025 sensor replacement is removed, and a second sensor near Sugarloaf
confirms the remote null result, underlining the value of redundant
sensors, and of a record of instrument changes, in long-term monitoring.

The DSN stations analyzed here continue to operate, and further sensors
across southern Arizona are adding to the network. As the records
lengthen through the decline of solar cycle 25, the solar and
artificial-light terms will separate more cleanly. Longer records at Mt
Bigelow and Kitt Peak will also show whether the post-2021 acceleration
seen by VIIRS-DNB appears in the zenith sky, and denser coverage will
map how far the brightening around Tucson extends.

\section*{Acknowledgements}

The DSN is operated under the auspices of the SoAZ Chapter of DarkSky
International.

We thank John Barentine for his collaboration in the pursuit of the DSN
project, as well as his insightful suggestions.

We thank Al Grauer and Hannes Gr\"oller of the Catalina Sky Survey for
their collaboration and access to NSB data at Cosmic Campground,
Morenci, KPNO and Mt.\ Lemmon. We thank Nicole Gonzalez (National Park
Service) and Greg McCurdy (Desert Research Institute) for their support
and assistance with data from the Chiricahua National Monument SQMs.

For their support and assistance with deployment of DSN units, we thank:
Dr.\ Mark Trueblood at Winer Observatory; Nils Julin at Saguaro National
Park; Superintendent Mike Medrano at Tumac\'acori National Historical
Park; Dr.\ Paul Gabor, Gary Gray (now retired) and Chris Johnson at the
Vatican Advanced Technology Telescope; Dr.\ Mitch McClaran at the Santa
Rita Experimental Range (SRER); Dr.\ Abe Karam at the National
Ecological Observatory Network (NEON); Mike Weasner and Ranger Mike Bain
at Oracle State Park; Dr.\ Connie Walker and Dr.\ Lori Allen at the
National Optical-Infrared Astronomy Research Laboratory (NOIRLab).

We are very grateful to the many private landowners, observatories, and
community partners who host monitoring stations. We thank Anthony
Tekatch of Unihedron for his timely assistance with SQM sensors. We
acknowledge the Stars4All consortium for development of the TESS sensor
technology and thank them for their assistance.

Our software development and the SQM and TESS sensor acquisition and
deployment have been supported in part by a grant from Pattern Energy.

This manuscript was developed with extensive use of Claude (Anthropic,
claude.ai), an AI language model, for drafting, structural editing,
figure generation, reference management, and document formatting. All
scientific content, observational data, analysis, and conclusions are
the work of the author, who reviewed, corrected, and takes full
responsibility for all content.

\appendix

\section{VIIRS-DNB regions} \label{app:regions}

Vertices of the polygons summed in Sections~\ref{sec:sat} and
\ref{sec:quality}, as entered in RLT (longitude, latitude in degrees,
WGS84; first vertex repeated to close the ring). Pixel counts are those
reported by RLT for its 15-arcsecond grid.

\textbf{Tucson} (2735 pixels; 8 vertices, centroid 32.214$^\circ$N,
110.903$^\circ$W): ($-$111.00562, 32.12413), ($-$111.02793, 32.23524),
($-$111.05427, 32.30841), ($-$110.94152, 32.31812), ($-$110.76946,
32.26823), ($-$110.73723, 32.14609), ($-$110.87399, 32.13665),
($-$110.92736, 32.09145), ($-$111.00562, 32.12413).

\textbf{Phoenix} (20,931 pixels; 10 vertices, centroid 33.467$^\circ$N,
111.976$^\circ$W): ($-$112.48163, 33.40933), ($-$112.48700, 33.66851),
($-$112.14558, 33.77238), ($-$111.87585, 33.69959), ($-$111.73016,
33.58547), ($-$111.38152, 33.32142), ($-$111.51239, 33.18097),
($-$111.68727, 33.18166), ($-$111.93349, 33.23055), ($-$112.11919,
33.31470), ($-$112.48163, 33.40933).

\textbf{Tubac} (111 pixels; 14 vertices, centroid 31.606$^\circ$N,
111.051$^\circ$W): ($-$111.05850, 31.64906), ($-$111.04429, 31.65014),
($-$111.03600, 31.62575), ($-$111.03552, 31.60799), ($-$111.04263,
31.58883), ($-$111.04301, 31.56262), ($-$111.04884, 31.55581),
($-$111.05470, 31.55614), ($-$111.06124, 31.56884), ($-$111.06032,
31.59207), ($-$111.06112, 31.61014), ($-$111.06663, 31.61451),
($-$111.06644, 31.62368), ($-$111.05911, 31.63460), ($-$111.05850,
31.64906).

\textbf{Dark reference region west of Tubac} (124 pixels; 4 vertices,
centroid 31.602$^\circ$N, 111.116$^\circ$W): ($-$111.12982, 31.64895),
($-$111.10876, 31.65000), ($-$111.09902, 31.55876), ($-$111.12547,
31.55774), ($-$111.12982, 31.64895).

\begin{figure*}[htbp]
\centering
\includegraphics[width=\textwidth]{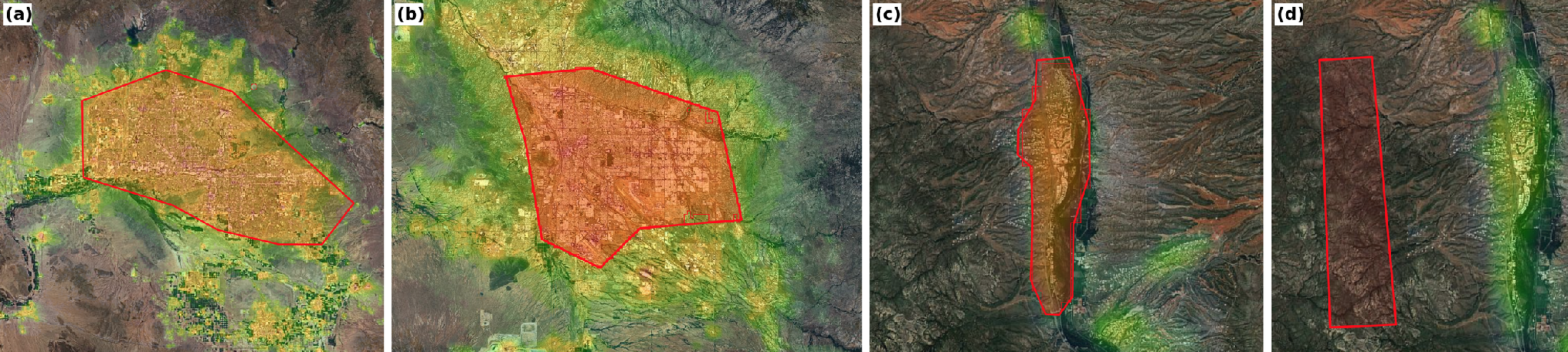}
\caption{The (a) Phoenix, (b) Tucson and (c) Tubac regions and (d) the
  dark reference region west of Tubac (red outlines) in RLT, with the
  VIIRS-DNB radiance overlay on satellite imagery (extracted by
  E.~Falco). North is up; scales differ between panels.
  \label{fig:regions}}
\end{figure*}


\begin{thebibliography}{99}

\bibitem[Cao et al.(2018)]{cao2018} Cao, C., Blonski, S., Wang, W.,
  Uprety, S., Shao, X., Choi, J., Lynch, E., \& Kalluri, S.\ 2018,
  NOAA-20 VIIRS-DNB on-orbit performance, data quality, and operational
  Cal/Val support, Proc.\ SPIE, 10764, 1076403,
  doi:10.1117/12.2324329

\bibitem[Cao et al.(2019)]{cao2019} Cao, C., Bai, Y., Wang, W., \&
  Choi, T.\ 2019, Radiometric inter-consistency of VIIRS DNB on Suomi
  NPP and NOAA-20 from observations of reflected lunar lights over deep
  convective clouds, Remote Sensing, 11, 934, doi:10.3390/rs11080934

\bibitem[Chen et al.(2017)]{chen2017} Chen, H., Xiong, X., Sun, C.,
  Chen, X., \& Chiang, K.\ 2017, Suomi-NPP VIIRS day--night band on-orbit
  calibration and performance, Journal of Applied Remote Sensing, 11,
  036019, doi:10.1117/1.JRS.11.036019

\bibitem[Chen et al.(2021)]{chen2021} Chen, H., Sun, C., Xiong, X.,
  Sarid, G., \& Sun, J.\ 2021, SNPP VIIRS Day Night Band: Ten years of
  on-orbit calibration and performance, Remote Sensing, 13, 4179,
  doi:10.3390/rs13204179

\bibitem[Elvidge et al.(2017)]{elvidge2017} Elvidge, C.~D., et al.\
  2017, VIIRS night-time lights, International Journal of Remote
  Sensing, 38, 5860

\bibitem[EOG(2026)]{eog} Earth Observation Group, Payne Institute for
  Public Policy, Colorado School of Mines, VIIRS monthly composites,
  \url{https://payneinstitute.mines.edu/eog/}

\bibitem[{Falco}(2026a)]{paper1} Falco, E.~E.\ 2026a, The Southern
  Arizona Dark Sky Network: A Regional Ground-Truth System for Night Sky
  Brightness Monitoring, submitted to Journal of Quantitative
  Spectroscopy and Radiative Transfer (Paper~I)

\bibitem[{Falco}(2026b)]{paper2} Falco, E.~E.\ 2026b, Detecting Clouds
  with Night-Sky-Brightness Photometers: Performance and Pitfalls, to be
  submitted to PASP (Paper~II)

\bibitem[Fiorentin et al.(2025)]{fiorentin2025} Fiorentin, P.,
  Cavazzani, S., Bertolo, A., Ortolani, S., Binotto, R., \& Saviane, I.\
  2025, SQM ageing and atmospheric conditions: How do they affect the
  long-term trend of night sky brightness measurements?, Sensors, 25,
  516, doi:10.3390/s25020516

\bibitem[Hsu et al.(2019)]{hsu2019} Hsu, N.~C., Lee, J., Sayer, A.~M.,
  Kim, W., Bettenhausen, C., \& Tsay, S.-C.\ 2019, VIIRS Deep Blue
  aerosol products over land: Extending the EOS long-term aerosol data
  records, J.\ Geophys.\ Res.\ Atmos., 124, 4026,
  doi:10.1029/2018JD029688

\bibitem[Kyba et al.(2023)]{kyba2023} Kyba, C.~C.~M., et al.\ 2023,
  Citizen scientists report global rapid reductions in the visibility of
  stars from 2011 to 2022, Science, 379, 265, doi:10.1126/science.abq7781

\bibitem[Levin(2017)]{levin2017} Levin, N.\ 2017, The impact of seasonal
  changes on observed nighttime brightness from 2014 to 2015 monthly
  VIIRS DNB composites, Remote Sensing of Environment, 193, 150,
  doi:10.1016/j.rse.2017.03.003

\bibitem[Matzka et al.(2021)]{matzka2021} Matzka, J., Stolle, C.,
  Yamazaki, Y., Bronkalla, O., \& Morschhauser, A.\ 2021, The geomagnetic
  Kp index and derived indices of geomagnetic activity, Space Weather,
  19, e2020SW002641, doi:10.1029/2020SW002641

\bibitem[RLT(2026)]{rlt} Radiance Light Trends,
  \url{https://lighttrends.lightpollutionmap.info/}

\bibitem[Rom\'an \& Stokes(2015)]{roman2015} Rom\'an, M.~O., \& Stokes,
  E.~C.\ 2015, Holidays in lights: Tracking cultural patterns in demand
  for energy services, Earth's Future, 3, 182, doi:10.1002/2014EF000285

\bibitem[Rom\'an et al.(2018)]{roman2018} Rom\'an, M.~O., et al.\ 2018,
  NASA's Black Marble nighttime lights product suite, Remote Sensing of
  Environment, 210, 113, doi:10.1016/j.rse.2018.03.017

\bibitem[SILSO World Data Center(2026)]{silso} SILSO World Data Center,
  Sunspot Number and Long-term Solar Observations, Royal Observatory of
  Belgium, \url{https://www.sidc.be/SILSO/}

\bibitem[Unihedron(2026)]{unihedron2026} Unihedron 2026, SQM-LU-DL
  Operator's Manual, version 20260924,
  \url{https://unihedron.com/projects/darksky/cd/SQM-LU-DL/SQM-LU-DL_Users_manual.pdf}

\bibitem[Vermote(2023)]{vermote2023} Vermote, E.\ 2023, VIIRS/NPP
  Vegetation Indices Monthly L3 Global 1km SIN Grid V002 [Dataset], NASA
  Land Processes Distributed Active Archive Center,
  doi:10.5067/VIIRS/VNP13A3.002

\end{thebibliography}
\end{document}